%% file: paper.tex
\makeatletter\def\input@path{{styles/}}\makeatother
\documentclass[preprint,12pt]{elsarticle}
\usepackage{amsmath,amssymb}
\usepackage{graphicx,booktabs,array,multirow}
\usepackage{xcolor,hyperref}
\usepackage{tikz}
\usetikzlibrary{arrows.meta}
\input{common/macros}
\input{common/xref_macros}
\input{common/xref_supp}
\graphicspath{{figures/}}
\hypersetup{colorlinks=true,linkcolor=blue!45!black,citecolor=blue!45!black,urlcolor=blue!45!black}
\usepackage{etoolbox}
\AtBeginEnvironment{table}{\setlength{\abovecaptionskip}{0pt}\setlength{\belowcaptionskip}{6pt}}
\journal{Computer Physics Communications}

\begin{document}
\begin{frontmatter}
\title{\GPXfull: GPU-Accelerated Beam-Beam Simulation for Future Colliders}
\author[slac]{Dimitrios Ntounis\corref{author}}
\author[slac]{Caterina Vernieri}
\author[cern]{Daniel Schulte}
\cortext[author]{Corresponding author. E-mail: dntounis@stanford.edu}
\address[slac]{SLAC National Accelerator Laboratory, Menlo Park, CA, USA}
\address[cern]{CERN, 1211 Geneva 23, Switzerland}

\begin{abstract}
Accurate beam--beam simulations are essential for predicting the luminosity and
beam-induced backgrounds of future lepton colliders, yet they are often accompanied by long runtimes, which limit the ability to obtain high-statistics simulations. In this work, we present \GPXfull (\GPX), a GPU implementation of the \GP Particle-In-Cell (PIC) program. \GPX maintains the same physics model as \GP, while porting most simulation processes to the GPU. We validate \GPX against \GP for a variety of collider scenarios and find that it reproduces the physics results of \GP with the same accuracy, while reducing simulation time by two orders of magnitude.

\end{abstract}
\end{frontmatter}

\input{paper/01_introduction}
\input{paper/02_gpu_implementation}
\input{paper/03_validation}
\input{paper/04_single_bx_performance}

\input{paper/05_throughput}
\input{paper/06_discussion}

\input{paper/07_conclusions}
\input{paper/08_declarations}

\appendix
\input{paper/A_program_usage}
\input{paper/B_physical_rates}

\clearpage
\begingroup
\raggedright
\bibliographystyle{styles/elsarticle-num}
\bibliography{common/bibliography}
\endgroup
\end{document}

%% file: common/macros.tex
\usepackage{xspace}
\newcommand{\GPname}{GUINEA-PIG}
\newcommand{\GPXname}{GPX}
\newcommand{\GPXfullname}{GUINEA-PIG~X}
\newcommand{\GP}{\GPname\xspace}
\newcommand{\GPpp}{\GPname++\xspace}
\newcommand{\GPX}{\GPXname\xspace}
\newcommand{\GPXfull}{\GPXfullname\xspace}
\newcommand{\FCCee}{FCC-ee\xspace}
\newcommand{\CCC}{C$^3$\xspace}
\usepackage[capitalise,noabbrev,nameinlink]{cleveref}
\crefformat{appendix}{#2#1#3}\Crefformat{appendix}{#2#1#3}
\crefmultiformat{appendix}{#2#1#3}{ and~#2#1#3}{, #2#1#3}{ and~#2#1#3}
\Crefmultiformat{appendix}{#2#1#3}{ and~#2#1#3}{, #2#1#3}{ and~#2#1#3}

%% file: paper/01_introduction.tex
\section{Introduction}
\label{sec:context}

When the bunches of a lepton collider intersect, each particle experiences the electromagnetic fields of the opposite bunch. As a result, particles radiate
beamstrahlung photons, which widen the
luminosity spectrum, and the photons and beam particles produce
incoherent electron--positron pairs through the Breit--Wheeler,
Bethe--Heitler, and Landau--Lifshitz
processes~\cite{breit_wheeler,bethe_heitler,landau_lifshitz_pairs},
together with muon pairs and hadronic
events~\cite{chen_barklow_peskin,ntounis2024bib}. Beamstrahlung theory
gives the overall scaling of these
effects~\cite{noble_beamstrahlung,yokoya_chen,chen_beamstrahlung}, but
the luminosity and beam-induced background (BIB) spectra are obtained with Monte Carlo particle-in-cell (PIC) codes. \GP
and its C++ version
\GPpp~\cite{schulte_guineapig_1996,schulte_thesis,guineapigpp,guineapigpp_pac07,guineapig_clic}
have traditionally been used for this task, both for linear colliders
such as CLIC~\cite{clic_cdr,clic_pip}, ILC~\cite{ilc_tdr},
\CCC~\cite{c3_design,c3_strategy}, and the
Linear Collider Facility~\cite{lcf,lcvision}, and for
circular colliders such as \FCCee~\cite{fcc_cdr,fcc_fsr_vol2}.

Evaluating the impact of the BIB on detector performance, and in turn
on physics measurements, requires these results with high statistics.
Background studies combine many independent bunch crossings (BXs), because an
accurate estimate of a rare high-energy tail, or of the effect of a
small change of a beam parameter, needs a large number of simulated
particles. Additionally, converged simulations require large numbers of macroparticles and refined grid resolutions, which likewise increase simulation time. 

A promising avenue for speeding up these simulations is parallelization through GPUs.
PIC codes for plasma and accelerator physics, such as
PIConGPU~\cite{piconpgu}, WarpX~\cite{warpx,warpx_beambeam}, and ImpactX~\cite{impactx}, have moved to GPUs, and
ring-collider beam--beam models run in parallel codes such as
BeamBeam3D~\cite{beambeam3d} and Xsuite~\cite{xsuite}. WarpX, in particular, covers similar
beam--beam physics as \GP but rests on different physics and numerical
models. It evolves both beams on
one three-dimensional grid with third-order particle shapes and creates
incoherent pairs from binary collisions within each cell, whereas \GP
cuts each bunch into longitudinal slices and solves a two-dimensional
Poisson equation for each pair of interacting
slices. WarpX has been compared with \GP for the
luminosity spectrum, the beamstrahlung photons, and the production of
secondary particles in several collider
cases~\cite{warpx_guineapig,warpx_beambeam}. All these codes, however, remain different from \GP, both in terms of the physics modeling assumptions and the full set of produced outputs, such as the luminosity spectrum, written as one record per
colliding pair of beam particles with their energies, position, and, for
polarized beams, spins, and the records of the beamstrahlung photons and
of the incoherent pairs tracked through the fields of both beams. Given that \GP remains the most widely used simulator for collider studies, our goal here is not to replace it with a different model
but to make \GP itself faster.

In this paper we present \GPXfull (\GPX), a GPU port of the \GP C++
program, written in CUDA~\cite{nickolls_cuda}, that keeps its physics
model and its input and output formats.
Studies built on \GP, whose model has been validated and used for the
designs of the colliders above, can therefore run on GPUs without
changing their input files or their analysis of the outputs.  In the
following, we refer to \GP and \GPX as the two simulators. Since the purpose of developing \GPX was to optimize the code's performance and achieve the highest speeds possible, we did not pursue bit-for-bit identical outputs: the processes moved to the GPU draw from different random streams, and the order in which GPU threads write to shared buffers changes from run to run, as discussed in~\cref{sec:checks}. Hence, \GPX aims at statistical equivalence with \GP, which we validate by comparing ensembles of independent BXs from the two simulators. 

Porting all the processes of a PIC code to a GPU comes with several complications. Although the fast Fourier transforms (FFTs) of the field solves map well onto existing GPU libraries, the remaining operations access memory irregularly and are harder to parallelize efficiently: the deposition of macroparticle charges on the grids, where many particles contribute to the same cell, the interpolation of the fields to the particle positions, the tracking of the beam particles, photons, and pairs, as well as the Monte Carlo loops over colliding cells that produce the luminosity and the secondary particles. The novelty of \GPX lies in running all these operations on the GPU while keeping the beam particles and fields there for the entire BX. The CPU keeps the serial steps, such as reading the input and writing the output, the storage of the photons and pairs, and the calls too small to benefit from the GPU. Additionally, since a single BX does not typically occupy an entire GPU, \GPX was built with the functionality to run several independent BXs concurrently on each GPU, which raises the throughput of a node.

As a result, \GPX reduces
the time of a single BX by two orders of magnitude for configurations representative of current BIB production studies~\cite{ntounis2026bbb,boscolo_fcc_ir}, making simulation campaigns with many BXs, high
macroparticle counts, and extensive parameter scans practical on a single GPU node.
For example, the 500 \FCCee~Z BXs of \cref{sec:pairs-ptheta} take
about 30 hours on a 54-core CPU node running one BX per core, and
less than half an hour on a node with four A100 GPUs
(\cref{sec:throughput}).

The paper is organized as follows.
\Cref{sec:method} describes the implementation of \GPX.
\Cref{sec:validation} lists the collider configurations and gives the statistical validation of the outputs of the two simulators,
\cref{sec:performance} the single-BX performance and
\cref{sec:throughput} the throughput of independent BXs. Reproducibility, limitations, and conclusions are discussed in~\cref{sec:discussion,sec:conclusion}.

%% file: paper/02_gpu_implementation.tex
\section{GPU implementation}
\label{sec:method}

\begin{figure}[tbp]
\centering
\resizebox{\linewidth}{!}{\input{figures/slicing}}
\caption{The time step of \GP and its mapping onto the GPU. \emph{Left}: each
bunch is cut into $n_z$ longitudinal slices, and in every time step the
slices that overlap at the interaction point interact. \emph{Middle}: for each
pair of overlapping slices the charge is deposited on transverse grids,
the fields are solved, and the macroparticles are moved, radiate
beamstrahlung, and collide cell by cell. \emph{Right}: in \GPX each of these
operations is a GPU kernel that runs over the macroparticles, grid
cells, or candidates in parallel, while the beams and fields stay in
device memory. The dashed arrows connect each step to
its kernel.}
\label{fig:slicing}
\end{figure}
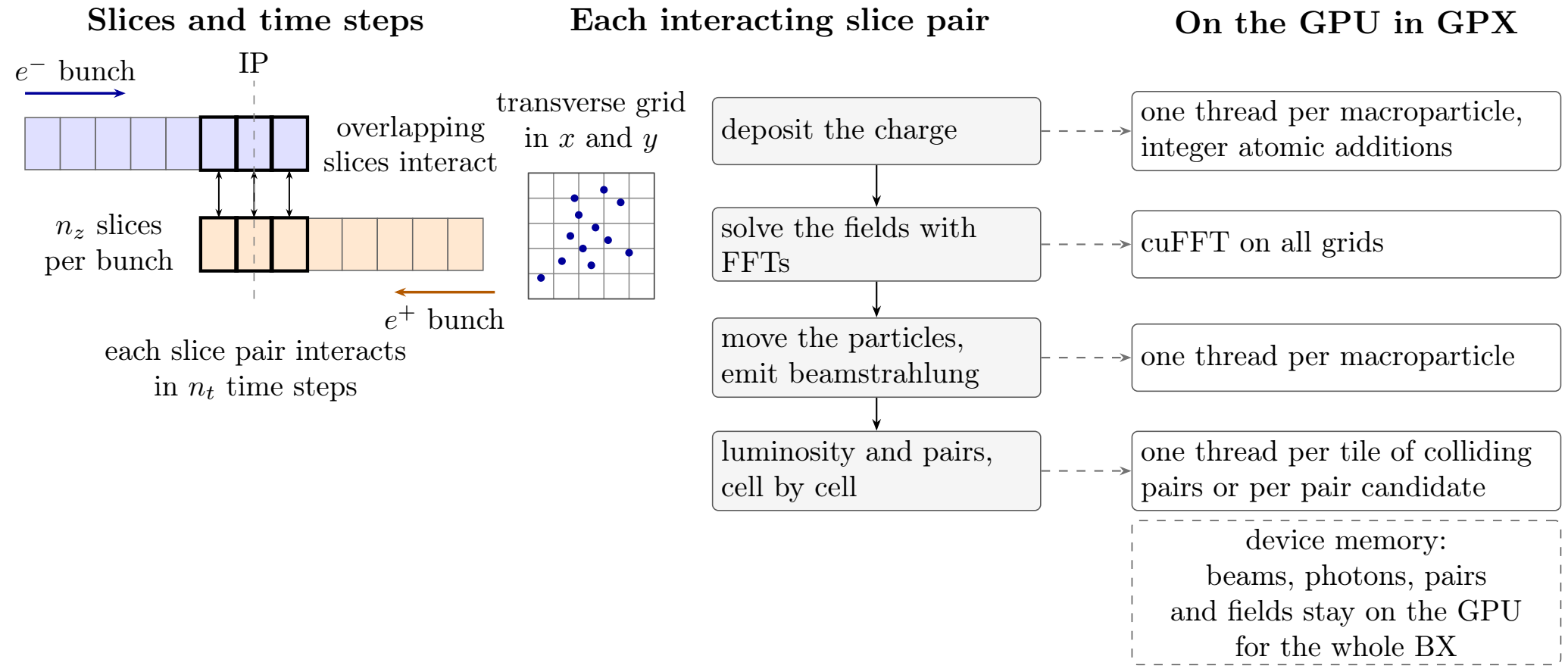

\GP represents each bunch by macroparticles, cuts it into
longitudinal slices, and lets the slices of the two bunches meet in
time steps on a set of transverse grids. \GPX keeps the \GP time step, which \cref{fig:slicing} illustrates: the overlapping slices deposit their
charge on the grids, the fields are solved and interpolated, the
particles are moved and emit beamstrahlung, and the luminosity and
secondary-production loops run over the colliding cells. Porting only
the field solver would leave the rest of the step on the host (CPU) and make
the host--device (GPU) copies the main cost. \GPX therefore keeps the beam
and the fields on the GPU for the whole BX and runs the per-cell loops
there as well. The photons and pairs are kept on the host, and the
kernels that read them work on packed copies transferred for each step. Each device path sits beside
the host code it replaces and can be switched off or checked against it,
as described in \cref{sec:checks}. We describe \GPX as run with
its distributed runtime preset, whose settings are given in
\cref{sec:usage}.

\subsection{Device residency}
\label{sec:residency}

A host routine that needs beam particles, such as the output, a host
fallback, or a diagnostic, copies back only the rows it reads.
Beamstrahlung photons are written directly into a device store and
sorted by cell, and pairs are tracked through the fields by a kernel on
its own stream.

\begin{figure}[tbp]
\centering
\resizebox{\linewidth}{!}{\input{figures/implementation}}
\caption{Execution and storage in \GPX. Within the slice loop (dashed
box), the beam and fields stay on the GPU. The host keeps the input, the
photon and pair stores, the book-keeping of kept pairs and muons, the
creation of coherent pairs, and the output. Grey arrows mark data that
cross between host and device during the step.}
\label{fig:implementation}
\end{figure}
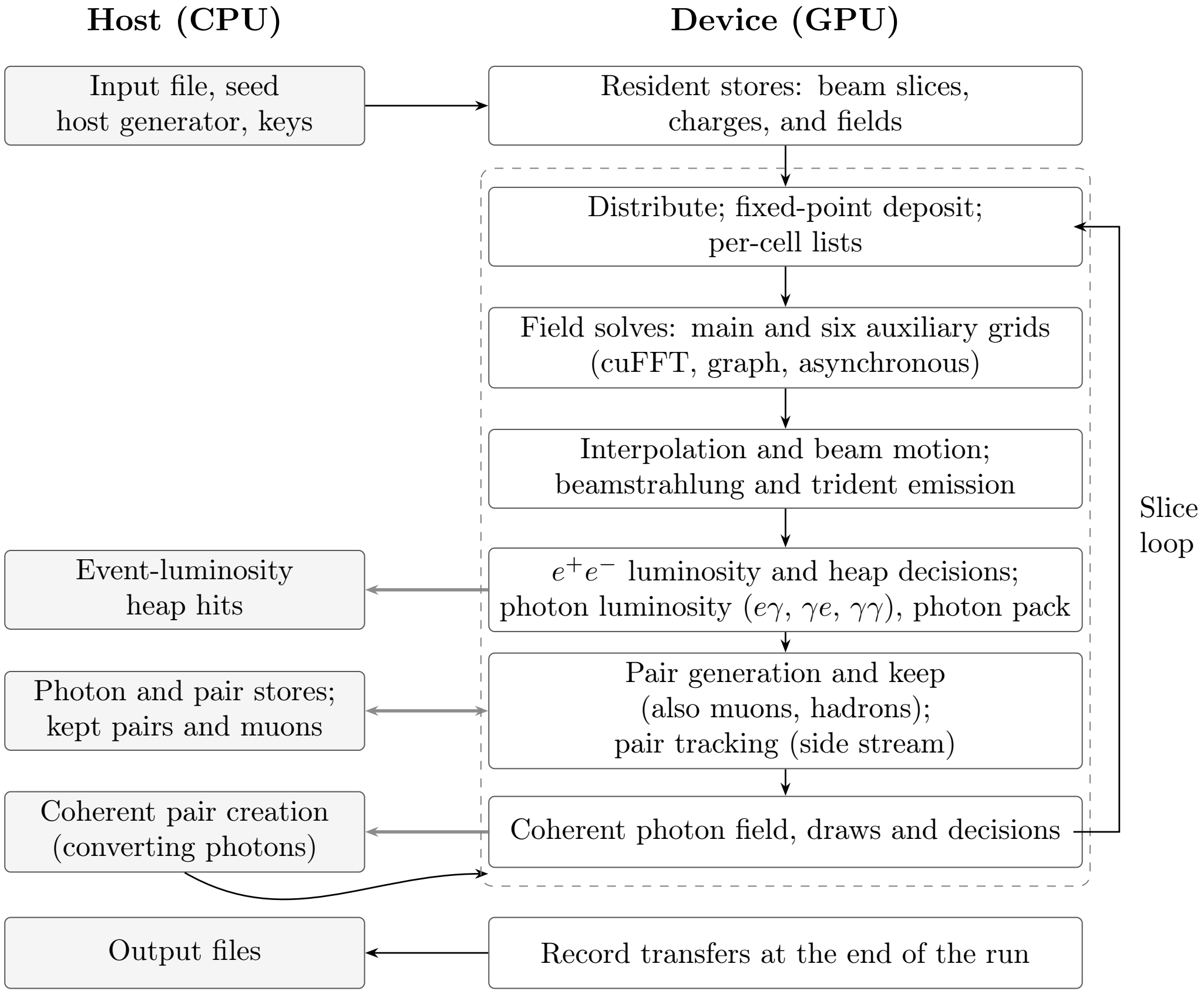

On the main grid, each charge contribution is rounded once to a 64-bit
fixed-point number and added with integer atomic operations. The
resolution of this number is $2^{-40}\approx10^{-12}$ of the
macroparticle charge, almost five orders of magnitude finer than the
relative precision $2^{-24}\approx6\times10^{-8}$ of the single-precision
fields and velocities. Because integer additions give the same result in
any order, the deposit does not depend on the thread schedule, and it
differs from the host deposit by at most this rounding, which the
code verifies on the first step of every run. The auxiliary grids use
floating-point atomic additions. As in \GP, the beam motion uses single precision for energies, velocities,
and fields and double precision for spins. \GPX accumulates the
transverse positions in double precision, whereas \GP stores them in
single precision.
\Cref{fig:implementation} shows which parts of a step run on each
side.

\subsection{Division of work and data movement}
\label{sec:dataflow}

Everything whose cost grows with the number of macroparticles, cells, or
candidates runs on the device. The host keeps the serial, rare, or small
work shown in \cref{fig:implementation}, as well as the
electron--positron luminosity calls with fewer than 1024 pairs, which are
cheaper there. In the \FCCee~Z configuration of \cref{sec:configs} these are about 3800 of the 66\,049 calls and
5.6\% of the pairs. Little data crosses the PCIe bus: in a traced
\FCCee~Z BX on the A100 a slice step copies on average about
100\,kB to the host in pieces of 5\,kB, so the copies cost latency rather
than bandwidth. Each process runs one complete BX, so independently
seeded BXs can share a GPU, overlapping through the NVIDIA
Multi-Process Service (MPS), or be spread over the GPUs of a node, as
studied in \cref{sec:throughput}.

\subsection{Field solves and numerical precision}
\label{sec:fields}

The transverse fields are obtained by FFT convolution with a Green's
function~\cite{hockney_eastwood}, computed with cuFFT~\cite{cufft} and
persistent plans. The six auxiliary-grid solves are issued
asynchronously as a captured CUDA graph~\cite{cudagraphs} and
synchronized only where their fields are read. They run as parallel branches when the L2 cache of
the GPU holds their combined working set, as for the \FCCee
configurations on the A100, and in series otherwise. The preset selects single-precision FFTs on a pruned
transform, while charges and potentials stay in double precision.
Converting the potential back does not restore the precision lost in
the transform, so we test the effect of this choice statistically in
\cref{sec:validation}. Capturing a
whole step as a CUDA graph and batching the auxiliary-grid FFT plans
were not faster and were not adopted.

\subsection{Luminosity, secondary production, and routes}
\label{sec:routes}

The electron--positron luminosity loop returns only the
event-luminosity hits to the host. The photon luminosity, that is the
luminosity of the $e\gamma$, $\gamma e$, and $\gamma\gamma$ collisions, is
computed for all colliding cells in one kernel. On steps where the
device moves the beam, this kernel reads the electron energies and
velocities after the move, as \GP does. Its Breit--Wheeler candidates,
photon--photon collisions that can create an electron--positron pair,
and the candidates of the pair-generation step sample the polar angle of
each pair by solving an angle equation.\footnote{The equation is that of
the host routine \texttt{PHYSTOOLS::mkit} in \texttt{src/physicalTools.cc},
and its device version is \texttt{gpx\_dev::mkit\_d} in
\texttt{src/gpu/pair\_bw\_device.h} of the \GPX repository.} \GPX takes the bisection steps of this
solver in single precision and continues in double precision as soon
as a Newton step is accepted or a decision is uncertain, so the
sampled angles equal those of the double-precision solver bit for bit. The
pair generation selects the candidates on the device and copies back
only the kept pairs. At \FCCee~Z with $10^6$ macroparticles this
replaces $\sim 400$~GB of copies per BX with less than one MB. For coherent pair creation,
the device evaluates the photon field and selects the photons that may
convert, and the host makes the final decision and creates the pairs. Muon candidates and hadron
counts stay on the device.

\GPX decides the route of each call before it draws a random
number, falls back to the host loop when the input file enables a feature
that the device path does not implement, such as jet production or
Compton scattering (\cref{sec:limitations}), and records every decision in
a receipt printed at the end of the run. The receipts of the validation
runs show that in the six configurations of \cref{sec:configs} every
enabled process runs on the device, except that the host completes the
coherent pair creation for the photons that the device has selected. The
electron--positron luminosity calls with fewer than 1024 pairs run on
the host by design, as described in \cref{sec:dataflow}.
Because the muon and hadron route and the device draws of coherent pair
creation change the random streams, we also compared them with the host
routes they replace in paired tests on linear-collider configurations and found them
statistically consistent.

\subsection{Random streams}
\label{sec:rng}

Host draws use the generator of \GP, a 64-bit linear congruential
generator, $x_{n+1}=a\,x_n+1 \bmod 2^{64}$ with $a=6364136223846793005$,
started from the seed of the run. All host processes draw from this one
sequence in the order of the calls, so a change in the number of draws anywhere
shifts every later draw. Device sampling instead uses counter-based
Philox streams~\cite{philox,curand_philox} in ten domains, one for each
device-sampled process or decision. A draw is addressed by a key derived
from the seed and the domain, a subsequence given by the logical index
of the particle, pair, or candidate in its call, and a counter, so it is
independent of thread scheduling. The kinematic draws of the
pair-generation step are the one exception: their key is one draw from
the host sequence per call. Because the
processes moved to the device draw from Philox rather than from the host
sequence, \GPX and \GP can only agree statistically, not bit for bit.

\subsection{Check modes, fallbacks, and reproducibility}
\label{sec:checks}

Each device path has an off switch that restores the code it replaces
and a check mode that runs both paths on the same input and either
stops the run or counts the mismatches in its receipt. The comparison
is bitwise for deposits, packs, decisions, and kept pairs, and to a
stated tolerance for floating-point sums. A failed device allocation
sends the call to the host path, which fault-injection tests exercise.

\GPX runs with the same input file, seed, and executable are not byte-identical,
because the auxiliary-grid deposit and the atomic counters that place
pairs and luminosity hits in their buffers depend on the order in which
threads arrive, and a last-bit difference in a field can change whether
a process occurs. In addition, the CPU and GPU round and order floating-point operations differently, as discussed in~\cref{sec:discussion}, so even identical random numbers would not make the outputs identical. In general, bitwise reproducible runs require fixed-order sums and ordered writes to the buffers, which we did not pursue because \GPX prioritizes speed: ordered writes need an extra counting pass or a sort before each buffer is filled, and fixed-order sums replace single atomic additions with ordered reductions. Agreement between runs, like agreement with \GP, is therefore statistical.

%% file: figures/slicing.tex
\begin{tikzpicture}[
  sl/.style={draw=black!60,minimum width=0.42cm,minimum height=0.62cm,inner sep=0pt},
  b1/.style={sl,fill=blue!12},
  b2/.style={sl,fill=orange!18},
  hit/.style={line width=1.1pt,draw=black},
  stp/.style={draw=black!65,rounded corners=2pt,align=flush left,font=\footnotesize,
    text width=3.7cm,minimum height=0.8cm,inner sep=3pt,fill=black!4},
  kern/.style={draw=black!65,rounded corners=2pt,align=flush left,font=\footnotesize,
    text width=4.9cm,minimum height=0.8cm,inner sep=3pt,fill=white},
  flow/.style={-{Stealth[length=4pt]},line width=.55pt},
  map/.style={-{Stealth[length=4pt]},line width=.55pt,dashed,draw=black!55},
  x=1cm,y=1cm]
\node[font=\bfseries\small] at (2.75,3.9) {Slices and time steps};
\foreach \i in {0,...,7} {\node[b1] (a\i) at (0.21+0.42*\i,2.45) {};}
\foreach \i in {0,...,7} {\node[b2] (b\i) at (2.31+0.42*\i,1.25) {};}
\foreach \i in {5,6,7} {\draw[hit] (a\i.south west) rectangle (a\i.north east);}
\foreach \i in {0,1,2} {\draw[hit] (b\i.south west) rectangle (b\i.north east);}
\foreach \i/\j in {5/0,6/1,7/2} {\draw[{Stealth[length=3pt]}-{Stealth[length=3pt]},line width=.5pt] (a\i.south)--(b\j.north);}
\draw[flow,line width=.9pt,blue!60!black] (0.0,3.05)--(1.2,3.05) node[midway,above,font=\footnotesize,text=black] {$e^-$ bunch};
\draw[flow,line width=.9pt,orange!70!black] (5.6,0.68)--(4.4,0.68) node[midway,below,font=\footnotesize,text=black] {$e^+$ bunch};
\draw[dashed,black!50] (2.73,0.6)--(2.73,3.2);
\node[font=\footnotesize,anchor=south] at (2.73,3.15) {IP};
\node[font=\footnotesize,align=center] at (1.0,1.25) {$n_z$ slices\\per bunch};
\node[font=\footnotesize,align=center] at (4.6,2.45) {overlapping\\slices interact};
\node[font=\footnotesize,align=center] at (2.75,-0.25) {each slice pair interacts\\in $n_t$ time steps};
\node[font=\bfseries\small] at (9.0,3.9) {Each interacting slice pair};
\draw[black!45,step=0.3] (6.00,0.6) grid (7.50,2.1);
\draw[black!70] (6.00,0.6) rectangle (7.50,2.1);
\foreach \p in {(6.15,0.85),(6.50,1.35),(6.65,1.2),(6.80,1.45),(6.60,1.6),(6.95,1.3),(6.40,1.05),(7.10,1.75),(6.75,1.0),(6.55,1.8),(7.20,1.15),(6.90,1.9)}
  {\fill[blue!60!black] \p circle (1.3pt);}
\node[font=\footnotesize,align=center,anchor=south] at (6.75,2.2) {transverse grid\\in $x$ and $y$};
\node[stp] (s1) at (10.15,2.6) {deposit the charge};
\node[stp] (s2) at (10.15,1.25) {solve the fields with FFTs};
\node[stp] (s3) at (10.15,-0.1) {move the particles,\\emit beamstrahlung};
\node[stp] (s4) at (10.15,-1.45) {luminosity and pairs,\\cell by cell};
\draw[flow] (s1)--(s2); \draw[flow] (s2)--(s3); \draw[flow] (s3)--(s4);
\node[font=\bfseries\small] at (15.75,3.9) {On the GPU in \GPX};
\node[kern] (k1) at (15.75,2.6) {one thread per macroparticle,\\integer atomic additions};
\node[kern] (k2) at (15.75,1.25) {cuFFT on all grids};
\node[kern] (k3) at (15.75,-0.1) {one thread per macroparticle};
\node[kern] (k4) at (15.75,-1.45) {one thread per tile of colliding\\pairs or per pair candidate};
\foreach \a/\b in {s1/k1,s2/k2,s3/k3,s4/k4} {\draw[map] (\a.east)--(\b.west);}
\node[draw=black!65,dashed,rounded corners=2pt,fill=white,font=\footnotesize,align=center,text width=4.9cm,inner sep=3pt]
  at (15.75,-2.9) {device memory: beams, photons, pairs\\and fields stay on the GPU\\for the whole BX};
\end{tikzpicture}

%% file: figures/implementation.tex
\begin{tikzpicture}[
  box/.style={draw=black!65,rounded corners=2pt,align=center,
    minimum height=0.85cm,inner sep=3pt,font=\footnotesize},
  host/.style={box,text width=4.1cm,fill=black!4},
  gpu/.style={box,text width=6.9cm,fill=white},
  flow/.style={-{Stealth[length=4.5pt]},line width=.55pt},
  xfer/.style={-{Stealth[length=4.5pt]},line width=1.1pt,draw=black!45},
  xferboth/.style={{Stealth[length=4.5pt]}-{Stealth[length=4.5pt]},line width=1.1pt,draw=black!45},
  x=1cm,y=1cm]
\node[font=\bfseries\small] at (-0.4,1.0) {Host (CPU)};
\node[font=\bfseries\small] at (6.8,1.0) {Device (GPU)};
\node[host] (input) at (-0.4,0) {Input file, seed\\host generator, keys};
\node[gpu] (store) at (6.8,0) {Resident stores: beam slices,\\charges, and fields};
\node[gpu] (dep) at (6.8,-1.45) {Distribute; fixed-point deposit;\\per-cell lists};
\node[gpu] (solve) at (6.8,-2.9) {Field solves: main and six auxiliary grids\\(cuFFT, graph, asynchronous)};
\node[gpu] (move) at (6.8,-4.35) {Interpolation and beam motion;\\beamstrahlung and trident emission};
\node[gpu] (lumi) at (6.8,-5.8) {$e^+e^-$ luminosity and heap decisions;\\photon luminosity ($e\gamma$, $\gamma e$, $\gamma\gamma$), photon pack};
\node[gpu] (pairs) at (6.8,-7.25) {Pair generation and keep (also muons, hadrons);\\pair tracking (side stream)};
\node[gpu] (coh) at (6.8,-8.7) {Coherent photon field, draws and decisions};
\node[host] (book) at (-0.4,-5.8) {Event-luminosity\\heap hits};
\node[host] (replay) at (-0.4,-7.25) {Photon and pair stores;\\kept pairs and muons};
\node[host] (cohh) at (-0.4,-8.7) {Coherent pair creation\\(converting photons)};
\node[host] (output) at (-0.4,-10.15) {Output files};
\node[gpu] (dump) at (6.8,-10.15) {Record transfers at the end of the run};
\draw[flow] (input)--(store);
\draw[flow] (store)--(dep);
\draw[flow] (dep)--(solve);
\draw[flow] (solve)--(move);
\draw[flow] (move)--(lumi);
\draw[flow] (lumi)--(pairs);
\draw[flow] (pairs)--(coh);
\draw[xfer] (lumi.west)--(book.east);
\draw[xferboth] (pairs.west)--(replay.east);
\draw[xfer] (coh.west)--(cohh.east);
\draw[flow] (cohh.south) to[out=-30,in=180] ([yshift=-2pt]coh.south west);
\draw[flow] (dump)--(output);
\draw[dashed,black!50,rounded corners=4pt] (3.15,-0.75) rectangle (10.45,-9.35);
\draw[flow] (10.25,-8.7)--++(.55,0)|-(10.25,-1.45);
\node[font=\footnotesize,align=left,anchor=west] at (10.9,-5.05) {Slice\\loop};
\end{tikzpicture}

%% file: paper/03_validation.tex
\section{Statistical validation against \GP}
\label{sec:validation}

Both simulators build the same initial beams from the seed, but the
processes that \GPX moves to the device draw from different random
streams, as described in \cref{sec:rng}, so the two simulators produce different
particles in each BX. We therefore compare
ensembles of independent BXs and test whether rates and
distributions agree within their statistical uncertainty. The same test
prescriptions are used for all collider configurations, with fifty
BXs of each simulator per configuration.

\input{paper/03a_collider_configurations}

\subsection{Rates, luminosity, and spectra}
\label{sec:rates}

We compare three quantities $Y$ per BX: the integrated $e^+e^-$
luminosity, the pair-particle yield, and the photon yield.
For each configuration and quantity $Y$ we compute the
BX-ensemble mean $\bar Y$, the average of $Y$ over the fifty
BXs simulated with each simulator, and compare the two simulators
through the relative difference
$(\bar Y_{\rm \GPX}-\bar Y_{\rm GP})/\bar Y_{\rm GP}$. Its uncertainty
follows from the per-seed differences $d_s=Y_s^{\rm \GPX}-Y_s^{\rm GP}$
of the two results: the interval is the 95\% Student-$t$ interval of the
mean of the fifty differences, with 49 degrees of freedom, divided by
$\bar Y_{\rm GP}$. An interval that contains zero means that the
simulators agree within the statistical precision of the ensemble. The pair yield is the
generator's weighted production estimator, counting both charges, and
the photon yield weights the saved records with each beam's
macroparticle weight.

\begin{figure}[tbp]
\centering
\includegraphics[width=\linewidth]{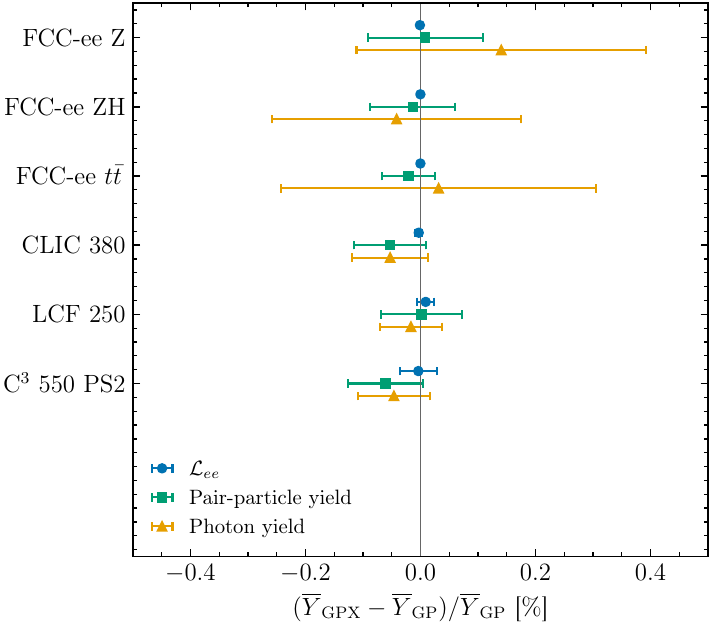}
\caption{Relative differences
$(\bar Y_{\rm \GPX}-\bar Y_{\rm GP})/\bar Y_{\rm GP}$ of the
BX-ensemble means of \GPX and \GP for the integrated $e^+e^-$
luminosity, the weighted pair-particle production, and the physical
photon yield. Intervals are paired Student-$t$ intervals over fifty
seeds, with 49 degrees of freedom and unadjusted 95\% coverage, scaled
by the \GP mean.}
\label{fig:rates}
\end{figure}

The results of the comparison are summarized in
\cref{fig:rates}, with the absolute means given in
\cref{sec:physics-tables}. The means of the two simulators are statistically compatible with zero in all cases.

\begin{figure}[tbp]
\centering
\includegraphics[width=\linewidth,height=.78\textheight,keepaspectratio]{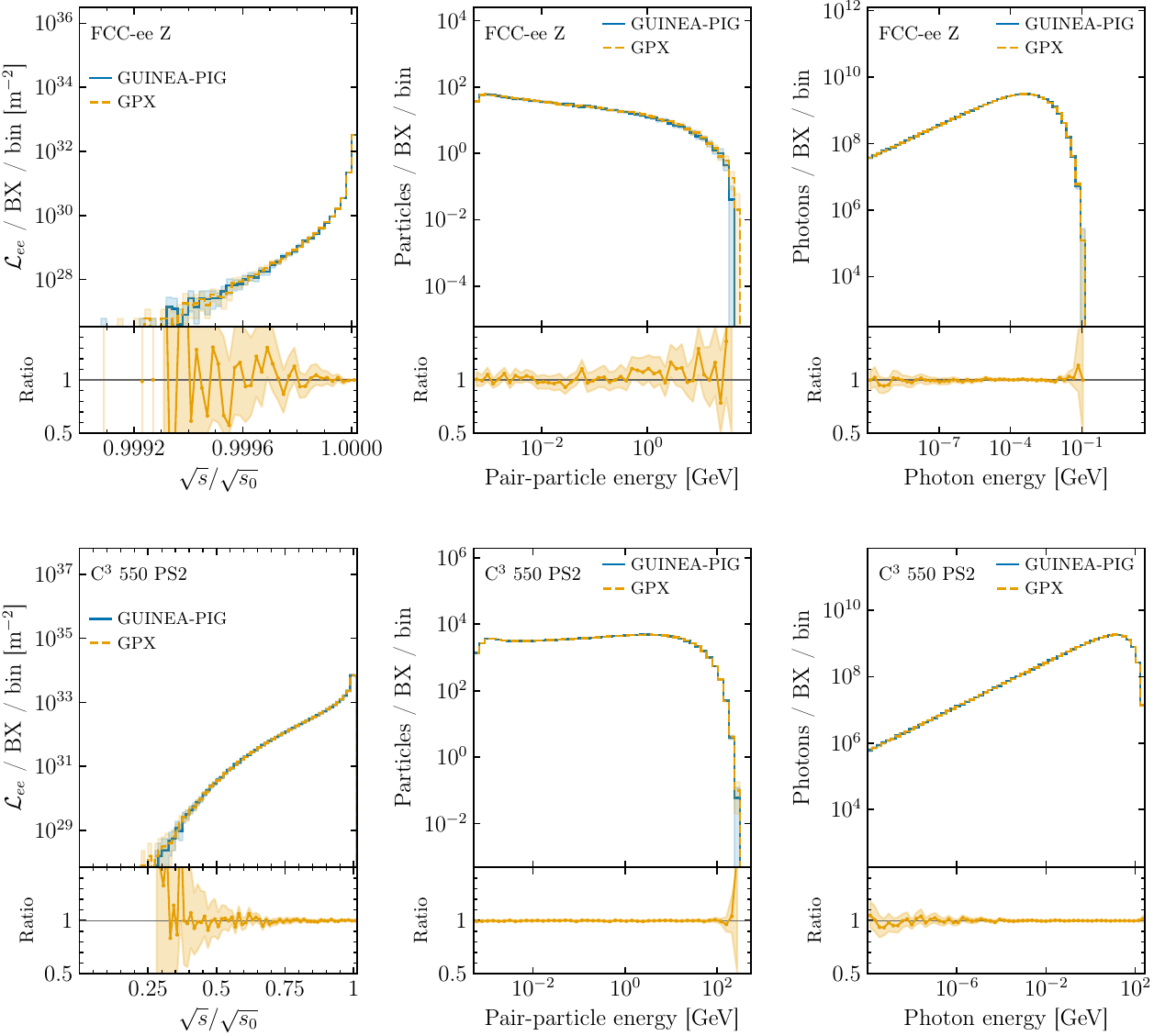}
\caption{Luminosity, pair-particle, and beamstrahlung-photon spectra for \FCCee~Z (\emph{upper rows}) and
\CCC~550~PS2 (\emph{lower rows}), as mean physical yield or luminosity per
BX and bin over fifty BXs simulated with each simulator. Bands are
95\% whole-BX bootstrap intervals from 2000 resamples, and the
ratio panels show \GPX/\GP with paired-bootstrap intervals.}
\label{fig:energy}
\end{figure}

In addition to the ensemble means, we compare the differential spectra of the luminosity and produced pairs and photons.
The comparison for two collider configurations, \FCCee~Z and
\CCC~550~PS2, is given in \cref{fig:energy}: over the whole range the
spectra agree within their bootstrap bands over whole
BXs~\cite{efron_bootstrap}, and the ratios are consistent with
one. The luminosity spectrum is shown in $\sqrt{s}/\sqrt{s_0}$, where
$\sqrt{s}=2\sqrt{E_1E_2}$ is the center-of-mass energy of a colliding
$e^+e^-$ pair after beamstrahlung and $\sqrt{s_0}$ its nominal value.
At \FCCee~Z, 91.8\% of the luminosity stays at the nominal energy,
against 26--31\% for the linear colliders. In all six configurations
the two simulators give the same fraction within $0.03\%$, and every
interval contains zero.

The bands of \cref{fig:energy} come from a bootstrap over whole BXs:
each of the 2000 resamples draws fifty BXs with replacement from the
ensemble of one simulator, and the band holds the central 95\% of the
resampled mean spectra in each bin. We resample whole BXs rather than
single records because the records of one BX share its beam history and
are correlated, so resampling single records would underestimate the
spread between BXs. The ratio intervals resample the same seeds for both
simulators, which keeps the pairing of the two ensembles.

\subsection{Pair kinematics and detector reach}
\label{sec:pairs-ptheta}

For studies of the impact of BIB particles on detector performance, it is important to isolate those particles that can reach sensitive detector components: \GP and \GPX could broadly agree in their physics outputs, but any statistically significant difference in the predicted rate of particles in the detector would lead to diverging conclusions for detector design. 

\begin{figure}[tbp]
\centering
\includegraphics[width=\linewidth]{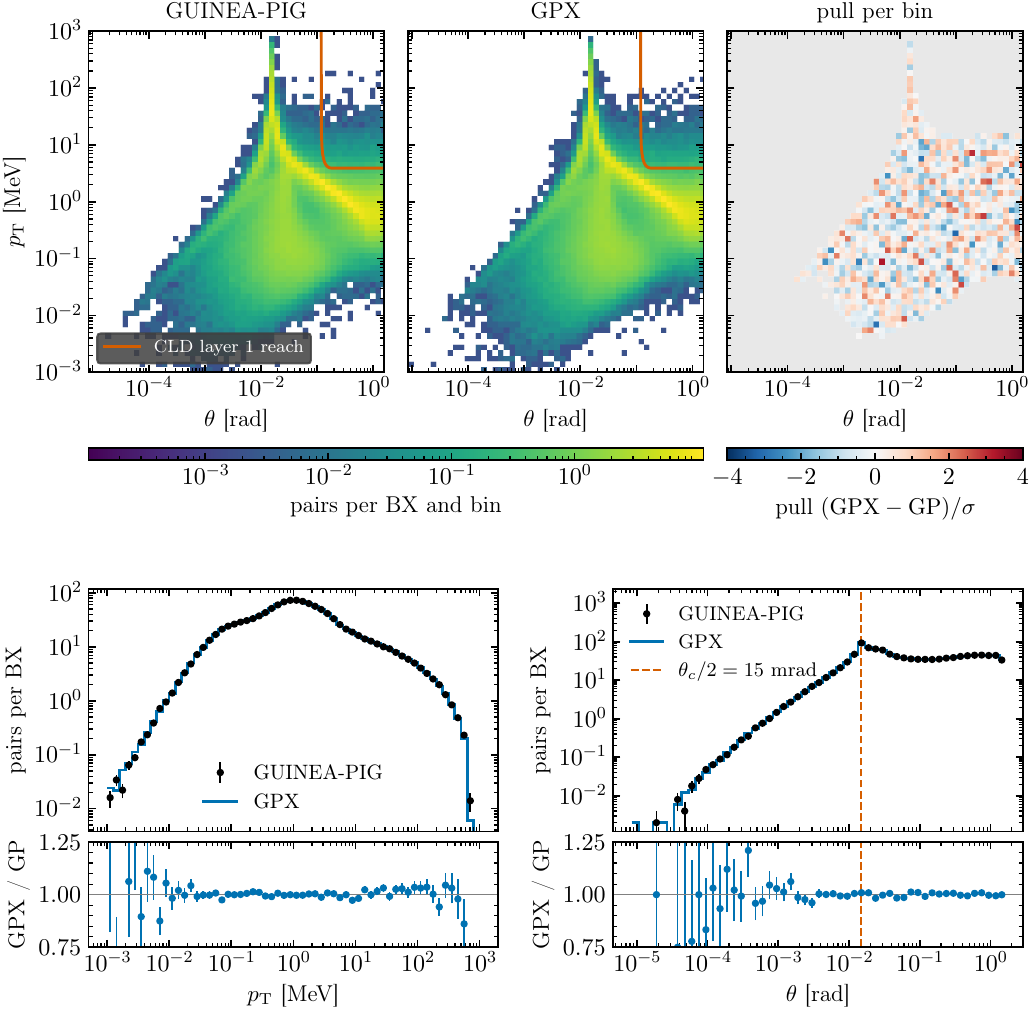}
\caption{Incoherent pairs at \FCCee~Z from 500 BXs simulated with
each simulator. \emph{Top}: mean number of pairs per BX in bins of polar
angle $\theta$, measured from the detector axis, and transverse momentum
$p_{\rm T}$ for \GP and \GPX, with the region that reaches the first CLD
vertex layer above and to the right of the orange line. Right, the pull
$(\bar n_{\rm \GPX}-\bar n_{\rm GP})/\sigma$ per bin with at least ten
pairs in both simulators. \emph{Bottom}: $p_{\rm T}$ and $\theta$ projections and
their \GPX/\GP ratios, with the direction of the outgoing beams at the
half crossing angle of 15\,mrad marked in the $\theta$ projection. Error bars are the standard errors over
BXs.}
\label{fig:pairs-ptheta}
\end{figure}

Broadly speaking, we can separate the produced incoherent pair particles into two populations based on how the beam fields deflect them after their creation: one population stays at small polar angles $\theta$, and another is deflected
to large angles. The latter population contains particles that are more likely to reach the detector elements closest to the interaction point (the vertex detector), provided they have sufficiently large transverse momentum $p_{\rm T}$, as discussed in Sec.~4.2 and App.~B of Ref.~\cite{ntounis2026bbb}. This is illustrated in~\cref{fig:pairs-ptheta}, which shows the $p_{\rm T} - \theta$ distribution of pair particles obtained from 500 BXs per simulator for \FCCee~Z, as well as the corresponding pulls between the two simulators. The bottom rows show the corresponding one-dimensional marginal distributions. All distributions are compatible between the two simulators within uncertainties. As an additional benchmark, the number of particles that reach the innermost vertex detector layer is obtained by counting the pairs that reach the first barrel layer of the CLD vertex
detector~\cite{cld}\footnote{The first layer of the CLD\_o2\_v08 geometry in the k4geo repository~\cite{k4geo} of Key4hep~\cite{key4hep}.} at a radius of $r=13$\,mm from the interaction point, within a longitudinal half length of $|z|\le109$\,mm, and assuming a detector solenoid field of $B=2$\,T. \GPX gives $7.41\pm0.15$ such pairs per
BX and \GP $7.16\pm0.16$, 
which are consistent at $1.1\sigma$.

\subsection{Record-level distribution tests}
\label{sec:marginal}

In addition to the above tests, we perform a more integrated assessment
of the statistical compatibility of the two simulators on the saved pair,
photon, and luminosity records, in the following two ways. First, a
two-sample Kolmogorov--Smirnov (K--S) test~\cite{smirnov} compares the
outputs of the two simulators column by column. The K--S tests cover the
seven non-constant pair columns, the three non-constant photon columns,
and the ten to sixteen non-constant columns of the luminosity record,
namely the energies, position, time, velocities, and, for the linear
colliders, spins, on the records of the fifty BXs pooled and
capped at $2\times10^5$ by a fixed random subsample. Because records of
one BX share its history, we also calibrate every column, and
$\sqrt{s}/\sqrt{s_0}$, with all saved records by swapping the simulator
labels of whole BXs within the seed pairs, 10\,000
times~\cite{good_permutation,phipson_smyth}.

Second, a gradient-boosted decision-tree classifier~\cite{lightgbm} is
trained to tell \GPX records from \GP records using all columns
jointly~\cite{friedman_c2st,lopezpaz_c2st}. If the two simulators produce
the same distributions, the classifier cannot separate them better than
it separates two independent samples of one simulator. Ten \GP--\GPX
pairings of different seeds give the cross value of the area under the
receiver operating characteristic curve (AUC), and ten \GP--\GP and ten
\GPX--\GPX pairings give null distributions that include the variation
between seeds of one simulator. We define the classifier offset $z_L$ as
the difference between the cross AUC and the mean of the \GP null, in
units of the standard deviation of that null, and compare the cross AUC
with both nulls in Welch tests~\cite{welch}. The classifier has 300 trees of depth six and is trained with five folds per seed pairing. 

\begin{figure}[tbp]
\centering
\includegraphics[width=\linewidth]{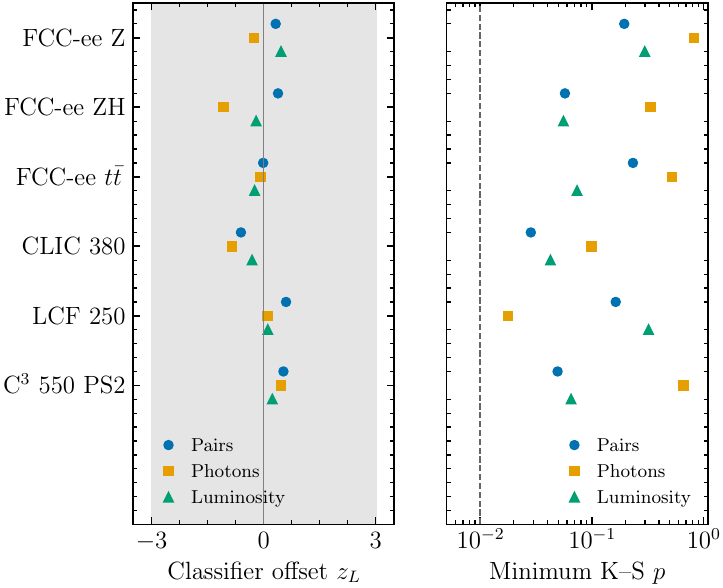}
\caption{Pair, photon, and luminosity record tests for the six
configurations, fifty BXs simulated with each simulator. Left:
classifier offset $z_L$, the distance of the cross AUC from the mean of
the \GP null in units of its standard deviation. The band marks
$\pm3$. Right: smallest capped-sample K--S probability among the
non-constant columns of each record. The dashed line marks 0.01.}
\label{fig:statistics}
\end{figure}

The results are presented in \cref{fig:statistics}. The left panel of \cref{fig:statistics} shows
$z_L$ for each configuration and record type. All values lie within
$\pm1.1$, well inside the $\pm3$ band, so the classifier finds no
multivariate difference between the simulators. All classifier
comparisons have $p>0.06$ against the \GP null, with a largest offset of
$1.08$ standard deviations for the \FCCee~ZH photons, and $p>0.10$
against the \GPX null. The right panel shows, for each record, the
smallest K--S probability among its columns, which stays above the 0.01
line in every case. None of the 132 column tests has a capped K--S
probability below 0.01, the smallest being $p=0.018$ for the LCF~250
photon energy. The whole-BX calibration flags two of 138 columns,
close to the 1.4 expected by chance: the CLIC~380 photon $v_x$, with
$p=0.0024$ and a K--S distance $D=6\times10^{-4}$, already flagged with
the first twenty seeds, and the \CCC~550~PS2 pair $v_z$, with $p=0.0074$
and $D=1.1\times10^{-3}$.

The yields of muon pairs and hadronic events in the linear-collider
configurations were also found to agree between the two simulators and
are not shown here. Coherent pairs and tridents are too rare in these
configurations to be compared.

%% file: paper/03a_collider_configurations.tex
\subsection{Simulation configurations}
\label{sec:configs}

\Cref{tab:configs}
lists the six configurations used in this paper: three \FCCee energies
and three linear colliders. Each configuration corresponds to one \GP input file, which
combines a block of beam parameters with a block of numerical settings
such as the grids and the numbers of slices and macroparticles. All configurations use seven field grids\footnote{The main grid
covers the colliding beams. Six auxiliary grids with the same number
of cells cover successively larger areas, up to twelve times the
horizontal extent of the main grid, and provide the fields on particles
outside the main grid, mainly the pairs~\cite{schulte_thesis,guineapig_clic}.} and
$10^5$ macroparticles per beam unless stated otherwise, and yields and
luminosity are given per BX. The numerical settings follow those of current BIB production studies, as detailed in the notes of~\cref{tab:configs}, and were not retuned for the timing comparison.

\begin{table}[tbp]
\caption{The six collider configurations evaluated in this study. The grid columns give the transverse resolution of each grid ($n_x$,$n_y$), the number of
longitudinal slices $n_z$, and the number of time steps per slice $n_t$.
Both beams share the population $N$, the
beam sizes $\sigma_{x,y,z}$, the beta functions, and the vertical waist
offset $w_y$. The \FCCee configurations collide at a full crossing angle of
30~mrad.}

\centering\small
\setlength{\tabcolsep}{3pt}
\resizebox{\linewidth}{!}{\input{tables/configurations}}
\par\smallskip
\begin{minipage}{\linewidth}\scriptsize
$^{a}$~The beam parameters of the current \FCCee machine--detector-interface
background production, for the LCC~V105 lattice.\\
$^{b}$~The GHC-lattice parameters of the FCC Feasibility Study Report
with the numerical settings of the Z configuration.\\
$^{c}$~The normalized emittances, $\beta^*$, and bunch length of
Ref.~\cite{clic_pip} with the population of Ref.~\cite{ntounis2024bib}.
The beam sizes are computed from the emittances and $\beta^*$.\\
$^{d}$~The 250~GeV low-power baseline of the Linear Collider
Facility~\cite{lcf}, with $\beta^*$ from Ref.~\cite{lcvision} and the
bunch length and energy spreads of the ILC parameter
tables~\cite{ilc_snowmass,ilc_staging2017}.
\end{minipage}
\label{tab:configs}
\end{table}

%% file: tables/configurations.tex
\begin{tabular}{lrrrrrrrrrrr}
\toprule
 & & \multicolumn{3}{c}{Grid} & \multicolumn{7}{c}{Beam} \\
\cmidrule(lr){3-5}\cmidrule(lr){6-12}
Configuration & $\sqrt{s}$ [GeV] & $n_x=n_y$ & $n_z$ & $n_t$ & $N/10^{10}$ & $\sigma_x$ [nm] & $\sigma_y$ [nm] & $\sigma_z$ [$\mu$m] & $\beta_x$ [mm] & $\beta_y$ [mm] & $w_y$ [$\mu$m] \\
\midrule
\FCCee{} Z~\cite{fcc_z_lcc_v105}$^{a}$ & 91.2 & 256 & 257 & 1 & 20.2 & 7994 & 35.2 & 16700 & 90 & 0.7 & 0 \\
\FCCee{} ZH~\cite{fcc_fsr_vol2}$^{b}$ & 240 & 256 & 257 & 1 & 16.9 & 12586 & 31.62 & 5590 & 240 & 1 & 0 \\
\FCCee{} $t\bar t$~\cite{fcc_fsr_vol2}$^{b}$ & 365 & 256 & 257 & 1 & 15.8 & 38536 & 42.99 & 2340 & 900 & 1.4 & 0 \\
CLIC 380~\cite{clic_pip,ntounis2024bib}$^{c}$ & 380 & 512 & 25 & 6 & 0.518 & 143 & 2.84 & 70 & 8 & 0.1 & 0 \\
LCF 250~\cite{lcf,lcvision,ilc_snowmass,ilc_staging2017}$^{d}$ & 250 & 512 & 25 & 6 & 2 & 515.5 & 7.659 & 300 & 13 & 0.41 & 0 \\
\CCC{} 550 PS2~\cite{ntounis2024bib} & 550 & 512 & 25 & 6 & 0.624 & 149.3 & 1.636 & 100 & 12 & 0.12 & 80 \\
\bottomrule
\end{tabular}

%% file: paper/04_single_bx_performance.tex
\section{Single-bunch-crossing performance}
\label{sec:performance}

With the statistical compatibility of the two simulators established, we proceed to compare their performance. We first evaluate the time that the two simulators need to complete one BX.
The rate at which a node completes many independent BXs follows in
\cref{sec:throughput}.

\subsection{Measurement definitions}

The process time $t_{\rm BX}$ of a BX is measured from the start
of the executable to its exit and includes reading the input file and writing
all outputs. The latency speedup
\begin{equation}
 S_{\rm latency}=\frac{t_{\rm BX}^{\rm CPU}}{t_{\rm BX}^{\rm \GPX}}
\end{equation}
is computed for each seed from a CPU and a \GPX BX of the same configuration
on the same node. The CPU reference is the legacy \GP executable with
single-threaded double-precision FFTs of the FFTW
library~\cite{fftw} on one pinned core, with transparent huge pages
disabled, which in a test on other nodes of the cluster had slowed a
legacy BX by a factor of 2.3 to 2.4, probably through cache aliasing in
its FFTs. \GPX runs with the distributed preset on one
GPU and one pinned core, so the speedup includes the choice of
single-precision FFTs.

\GPX prints the wall time of its simulation step without synchronizing
the device, which we call the drain-free step time. Drained runs bracket each phase
with a device synchronization, which serializes the overlapped work, and
are used only to attribute the cost to phases.

Every timing job held an exclusive node, with two AMD EPYC~7542
processors for the A100 and two Intel Xeon Gold~5118 processors for the
RTX 2080 Ti. We ran five seeds per configuration and report medians over
seeds with the minimum and maximum. 

\subsection{Latency across configurations \& time breakdown}
\label{sec:latency}

\begin{figure}[tbp]
\centering
\includegraphics[width=\linewidth]{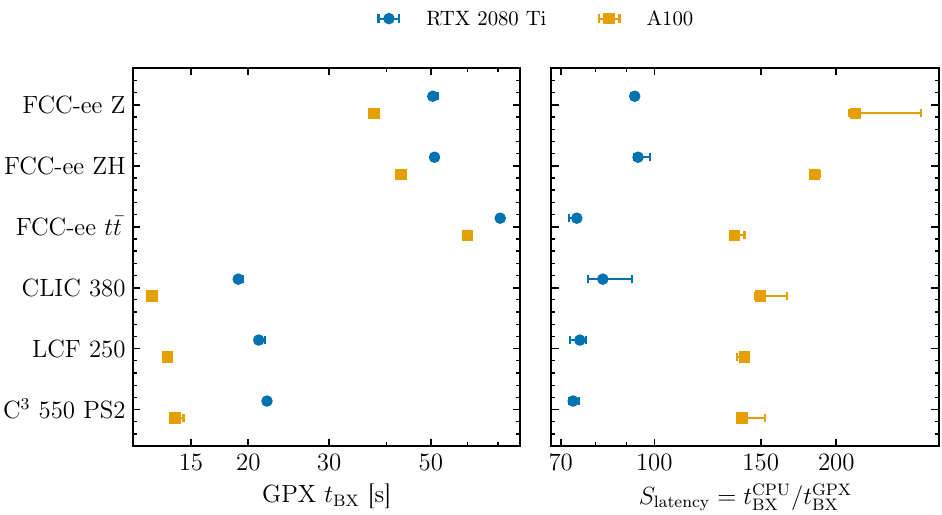}
\caption{Single-BX latency. Left: \GPX process time. Right: the
speedup $S_{\rm latency}$ over \GP on one core of the same node. Points
are medians over five seeds, and bars span the minimum and maximum. Each GPU class has its own
CPU reference.}
\label{fig:latency}
\end{figure}

The process times of both simulators and their ratio for the six
configurations are summarized in \cref{tab:latency} and
\cref{fig:latency}. In every configuration \GPX completes a BX
about two orders of magnitude faster than \GP: on the A100 node the
speedup ranges from 136 for \FCCee~$t\bar t$ to 215 for \FCCee~Z, and on
the RTX node from 73 for \CCC~550~PS2 to 94 for \FCCee~ZH. The \FCCee
configurations gain most, because
\GP spends most of the time in the serial FFT solves of
their slice steps, which \GPX replaces with cuFFT. The linear-collider
configurations cost \GP less, and start-up and output, which take about 4 to
5\,s on the A100, are a large part of their \GPX BX: on the A100 the
drain-free step time is 97\% to 98\% of the process time for the \FCCee
configurations and 64\% to 66\% for the linear-collider configurations. 

\begin{figure}[tbp]
\centering
\includegraphics[width=\linewidth]{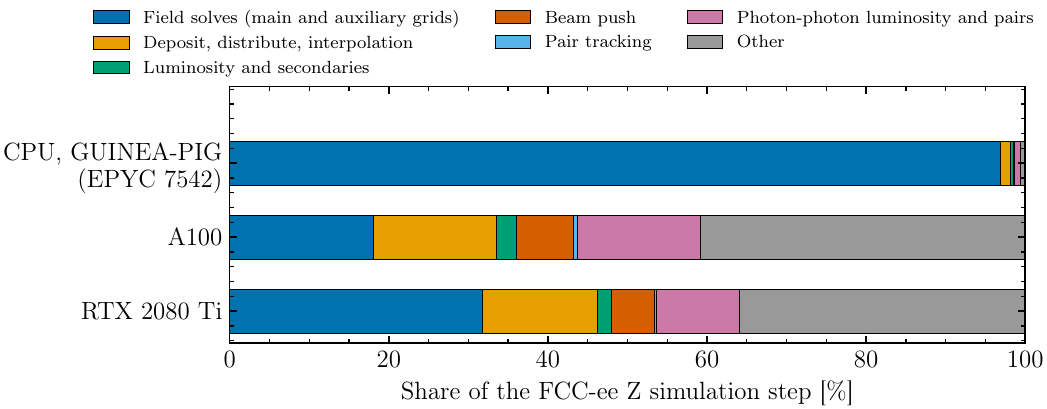}
\caption{Disjoint phase shares of the \FCCee~Z simulation step, drained on the two GPUs and, in the top bar, for \GP on
one EPYC~7542 core.}
\label{fig:profiles}
\end{figure}

\label{sec:profile}
The cost of one drained \FCCee~Z BX per GPU class is broken down
by phase in \cref{fig:profiles}. The drained step takes 50.1\,s on
the A100 and 64.1\,s on the RTX 2080 Ti, against 36.3\,s and 49.2\,s
drain-free, or 0.55\,ms and 0.75\,ms per slice step. The field solves
take 18\% of the drained step on the A100 and 32\% on the RTX 2080 Ti,
where the auxiliary solves run in series, as noted in
\cref{sec:fields}. Luminosity and secondary production take 18\% and
12\%, and the time outside the named phases, which includes the host
book-keeping, 41\% and 36\%.
On one CPU core the field solves take 97\% of the legacy simulation
step, so the port removes the dominant cost of \GP.

A Nsight Systems trace of a drain-free BX shows the GPU busy for only 57\% of the wall time. With 66\,049 short
steps per BX, the step is limited by its per-step latency more
than by arithmetic or memory bandwidth, so cheaper transforms alone
could remove at most the field-solve share.

\begin{table}[tbp]
\caption{Process times $t_{\rm BX}$ of \GP on one core and \GPX on one
GPU of the same node, as medians over five seeds, and the speedup, given
as the median with the minimum and maximum of the five seed-paired
ratios.}
\label{tab:latency}
\centering\small
\setlength{\tabcolsep}{3pt}
\resizebox{\linewidth}{!}{\input{tables/latency}}
\end{table}

\subsection{Scaling with the number of macroparticles}
\label{sec:scaling}

\begin{figure}[tbp]
\centering
\includegraphics[width=\linewidth]{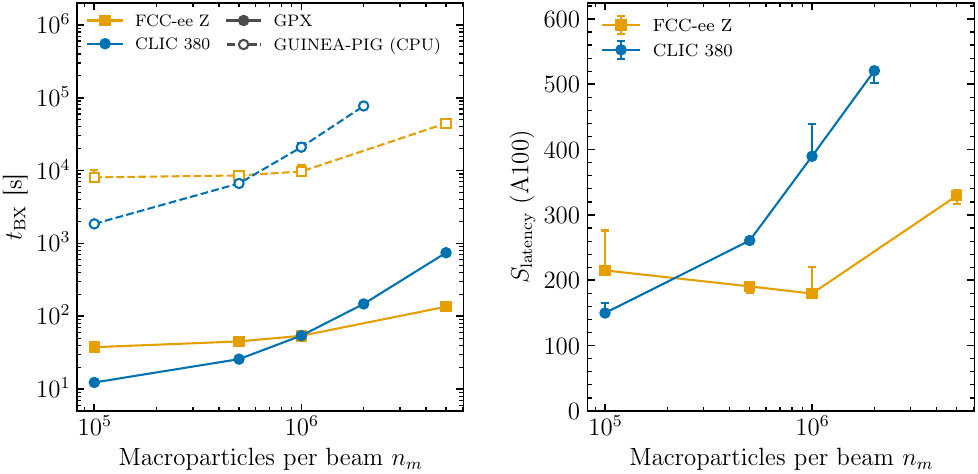}
\caption{Scaling with the number of macroparticles per beam on the A100
node. Left: process time of \GPX, filled markers, and \GP, open
markers. Right: speedup. Points are medians over five seeds, and bars
span the minimum and maximum. CLIC~380 at $5\times10^6$ was run with \GPX
only.}
\label{fig:scaling}
\end{figure}

Both simulators have costs that do not depend on the number of
macroparticles, chiefly the field solves and, in \GPX, a fixed overhead
per slice step, and costs that grow with it. The number of photon
pairs tested for photon--photon collisions grows with the square of the
number of macroparticles; for CLIC~380 at $5\times10^6$ macroparticles
per beam, the search for these pairs takes 88\% of the \GPX kernel time. \Cref{fig:scaling} shows the scaling on the A100 node,
with five seeds at each point. For \FCCee~Z, where the fixed costs
dominate, the speedup is 215, 191, and 180 at $10^5$, $5\times10^5$, and
$10^6$ macroparticles per beam, and 329 at $5\times10^6$. For CLIC~380 it
grows from 150 at $10^5$ to 390 at $10^6$ and 521 at $2\times10^6$. At
$5\times10^6$, CLIC~380 was run with \GPX only, at 745\,s per BX; one \GP
BX would take about five days, as extrapolated from the \GP times at lower counts.

The scaling matters because the results of a beam--beam simulation
depend on its numerical settings. The luminosity spectrum and the
background yields can be trusted only once they no longer change when
the number of macroparticles and the grid resolution are increased,
and checking this requires runs at several increasing counts, each more
expensive than the last. Because the speedup stays near 200 or grows
with the number of macroparticles, \GPX makes such convergence studies
affordable at counts where a single \GP BX takes hours.

%% file: tables/latency.tex
\begin{tabular}{lrrrrrr}
\toprule
 & \multicolumn{3}{c}{RTX 2080 Ti node} & \multicolumn{3}{c}{A100 node} \\
\cmidrule(lr){2-4}\cmidrule(lr){5-7}
Configuration & CPU [s] & \GPX{} [s] & $S_{\rm latency}$ & CPU [s] & \GPX{} [s] & $S_{\rm latency}$ \\
\midrule
\FCCee{} Z & 4667 & 50.5 & 92.8\,[91.5, 94.1] & 8063 & 37.6 & 215.2\,[210.1, 276.3] \\
\FCCee{} ZH & 4762 & 50.9 & 94.0\,[92.6, 98.3] & 7939 & 43.1 & 184.1\,[182.1, 187.8] \\
\FCCee{} $t\bar t$ & 5206 & 70.8 & 74.4\,[72.2, 75.4] & 8176 & 60.1 & 135.7\,[134.4, 141.0] \\
CLIC 380 & 1538 & 19.0 & 82.2\,[77.6, 91.8] & 1854 & 12.3 & 149.9\,[147.0, 165.6] \\
LCF 250 & 1572 & 21.1 & 75.3\,[72.4, 77.2] & 1881 & 13.3 & 141.0\,[137.2, 142.7] \\
\CCC{} 550 PS2 & 1624 & 22.0 & 73.4\,[72.3, 74.9] & 1919 & 13.8 & 139.6\,[137.4, 152.3] \\
\bottomrule
\end{tabular}

%% file: paper/05_throughput.tex
\section{Throughput of independent bunch crossings}
\label{sec:throughput}

As mentioned earlier, high-statistics studies require many independent BXs, so the relevant figure of merit is
the rate at which a node completes them. For a wave of $M$ simultaneous
BXs with makespan $T$ we report the throughput
\begin{equation}
 R=\frac{3600\,M}{T}\quad[\text{BX/h}],
\end{equation}
which is a separate result from the latency of
\cref{sec:performance}, since an individual BX takes longer when it shares
a GPU. Sharing a GPU nevertheless raises the throughput. A single BX
leaves the GPU idle for much of its wall time, while its host thread
launches kernels and waits for copies, as shown in \cref{sec:profile},
and the other BXs on the same GPU fill these gaps, so the node completes
more BXs per hour although each of them takes longer.

\subsection{Setup}

We measured \FCCee~Z waves on two exclusive nodes of the types used in
\cref{sec:performance}, one with ten RTX 2080 Ti GPUs and one with
four A100-SXM4 GPUs. Each active GPU runs a private MPS daemon and each
BX is pinned to its own physical core, with two cores reserved,
which limits a wave to 18 and 54 BXs, respectively. We scanned 1 to 18 BXs
on one GPU and up to ten GPUs on the RTX node, and 1 to 48 BXs on
one GPU and up to four GPUs on the A100 node, running every point twice.
The CPU baseline runs 18 and 54 legacy BXs at once, one per core,
with the same configuration and seeds on nodes of the same types.

\subsection{Results}

\begin{figure}[tbp]
\centering
\includegraphics[width=\linewidth]{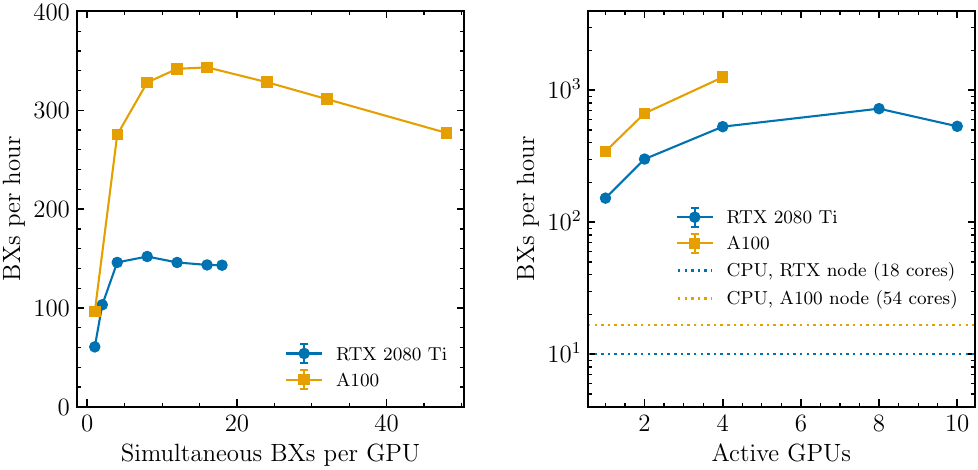}
\caption{\FCCee~Z wave throughput on the two exclusively allocated
nodes. \emph{Left}: simultaneous BXs on one GPU. \emph{Right}: the best mean
rate for each number of active GPUs, with the
matched CPU waves of the same node type as dotted lines. Bars span the two repetitions, run
forward and then in reverse, without early stopping.}
\label{fig:one-gpu-throughput}
\end{figure}

\Cref{fig:one-gpu-throughput} shows the single-GPU scans and
the best mean rate for each number of active GPUs. One RTX 2080 Ti
saturates at 152 BXs per hour with eight simultaneous BXs
and gives 143 with 18. The RTX node reaches 724 BXs per hour with eight GPUs
running two BXs each, whereas ten GPUs give 532, since the
18-core budget leaves room for only one BX on each. One A100 peaks
at 344 BXs per hour with 16 simultaneous BXs and falls to
277 at 48, and four A100s reach 1253 per hour at 13 BXs each,
the most the 54-core budget allows. The best GPU
schedules thus deliver 72 times the throughput of the matched CPU waves
on the RTX node and 76 times on the A100 node, as listed in
\cref{tab:schedules}.

A GPU node costs more to buy and to operate than a CPU node, so the
fair comparison between the two is the cost per BX rather than the
throughput alone. That cost depends on the hardware prices and
operating conditions of each computing site, and we do not evaluate it
here.

\begin{table}[tbp]
\caption{Best tested GPU wave schedules and the matched legacy CPU waves
on nodes of the same type. For a schedule $G\times b$, $G$ is the number of
active GPUs and $b$ the number of simultaneous BXs per GPU. Both
repetitions' makespans are listed.}
\label{tab:schedules}
\centering\small
\setlength{\tabcolsep}{3pt}
\resizebox{\linewidth}{!}{\input{tables/schedules}}
\end{table}

%% file: tables/schedules.tex
\begin{tabular}{llrrr}
\toprule
Node & Wave & BXs & Makespans [s] & Mean [BX/h] \\
\midrule
\multirow{2}{*}{RTX node} & 18 CPU BXs & 18 & 6680.3, 6237.5 & 10.04 \\
 & $8\times2$ GPU BXs & 16 & 80.9, 78.3 & 723.9 \\
\addlinespace[3pt]
\multirow{2}{*}{A100 node} & 54 CPU BXs & 54 & 11865.9, 11593.2 & 16.58 \\
 & $4\times13$ GPU BXs & 52 & 149.5, 149.3 & 1253.1 \\
\bottomrule
\end{tabular}

%% file: paper/06_discussion.tex
\section{Reproducibility, interpretation, and limitations}
\label{sec:discussion}

Every \GPX result in this paper comes from one source version, built with GCC~11.5 and CUDA~12.8 into one
executable per GPU class and run with the
distributed preset.
The record of each BX holds the input file, executable, and output
checksums with its environment, host, core, and GPU. Each campaign was
fixed before its first run in a committed rule file that lists the
configurations, seeds, arms, and analysis. 

\subsection{Numerical interpretation}

\GPX and \GP do not produce the same individual records: their random
streams differ, the FFTs run in single precision, and the order of
floating-point sums differs. The validation of
\cref{sec:validation} therefore tests whether the observables used
downstream agree within their statistical uncertainty. With
double-precision FFTs the
\FCCee~Z and \CCC~550~PS2 ensembles change by at most $0.002\%$, more
than seventy times less than the largest difference from \GP, so the
single-precision FFT does not limit the agreement.

\subsection{Performance interpretation}

The latency gain comes from replacing the serial FFT solves and moving
the per-cell loops to the device. The \FCCee configurations, bound by a fixed cost per slice step,
gain most at low particle count, whereas the linear-collider configurations spend
more of their time in luminosity and secondary production, which grows
with the particle count. For example, the A100 speedup of CLIC~380 rises from 150 at
$10^5$ to 390 at $10^6$ and 521 at $2\times10^6$ macroparticles.

\subsection{Limitations}
\label{sec:limitations}

\paragraph{Program behavior}
Runs with the same input file, seed, and executable are not bitwise
reproducible, as discussed in \cref{sec:checks}. Input files that enable jet
production, Compton scattering, or the \texttt{beam\_pair} option compute
the photon luminosity on the host, and the jet, Bhabha, cross-section,
ISR, and \texttt{do\_prod} options do the same for the
electron--positron loop. These routes, described in \cref{sec:routes},
are correct but slower. None of the six configurations enables these
options, so they were not ported in this work, and moving them to the
GPU remains future work.

\paragraph{Timing scope}
Latency uses five seeds per configuration and throughput two
repetitions per point, so the spreads are not confidence intervals. Each
GPU class has its own legacy reference on its own CPU model, the legacy
compiler flags are not known, and a single core does not represent
every CPU deployment. The phase profiles come from one drained BX
per GPU class.

\paragraph{Hardware scope}
Because it relies on CUDA, \GPX currently runs only on NVIDIA GPUs.
The timings and the validation ensembles come from two GPU classes at
one site. We also built and ran \GPX unmodified at CERN, on the
interactive lxplus service~\cite{lxplus} and the HTCondor batch service, with
A100-PCIE, T4, and H100~NVL GPUs: the A100-PCIE and the T4 give the
A100-SXM4 verdicts in every comparison of the validation runs with \GP,
and on the H100 all twelve \FCCee~Z output scalars are equivalent with
120 seeds. On these shared batch nodes, the median BX took 1.2--1.9 times as long on the A100-PCIE and 1.7--2.5 times as long on the T4 as on the A100-SXM4 node of~\cref{sec:performance}, and 0.7--0.8 times as long on the H100. 

\subsection{Software availability}
\label{sec:software}

Along with this publication, we release the official code of \GPX~v1.0.1: \url{https://gitlab.cern.ch/dntounis/gpx/-/tree/v1.0.1}, built as a fork of the official \GP repository. The
repository also contains the runtime preset and the example BX with its
validation script and reference outputs.

%% file: paper/07_conclusions.tex
\section{Conclusions}
\label{sec:conclusion}

\GPX runs the \GP BX on an NVIDIA GPU with the same physics model
and the same input and output files. Beyond the field solves, it moves the charge deposition, the field interpolation, the particle tracking, and the secondary production to the GPU, keeps the beam and fields there for the whole BX, and runs independent BXs concurrently on each GPU. On three \FCCee and three
linear-collider configurations, representative of current beam-background production studies, its outputs are statistically
consistent with those of \GP. A BX runs 136 to 215 times faster on an A100 and 73 to
94 times faster on an RTX 2080 Ti than \GP on one core of the same
node, and 180 to 390 times faster on the A100 at $10^6$ macroparticles
per beam. A four-GPU A100 node delivers 1253 \FCCee~Z BXs per
hour, 76 times the throughput of a node's CPU cores running \GP.

Since \GPX reads the same input files and writes the same outputs,
existing \GP studies can adopt it without changes to their
configurations or analyses, and the gains above apply directly to them. With one BX of the configurations studied
here taking about a minute or less on one GPU, instead of up to a few
hours on one CPU core, studies that were limited by the computational cost of \GP become
practical on a single GPU node: background estimates from many
independent seeds, scans of beam parameters and of beam jitter, and
simulations with larger macroparticle counts and finer grids to check
the convergence of the results.

%% file: paper/08_declarations.tex
\section*{Data availability}
\begingroup\sloppy
The data behind the figures and tables are available on
Zenodo~\cite{gpx_data}. The \GPX source code is a
modified version of \GP and is released as per~\cref{sec:software}.

\par\endgroup

\section*{CRediT authorship contribution statement}

Dimitris Ntounis: Conceptualization, Methodology, Software, Validation,
Formal analysis, Investigation, Data curation, Visualization, Writing --
original draft. Caterina Vernieri: Writing -- review \& editing,
Supervision, Funding acquisition. Daniel Schulte: Writing -- review \&
editing, Supervision.

\section*{Declaration of competing interest}
The authors declare that they have no known competing financial
interests or personal relationships that could have appeared to influence
the work reported in this paper.

\section*{Declaration of generative AI and AI-assisted technologies in the
manuscript preparation process}

During the preparation of this work, the authors used Anthropic's Claude in order to help with the drafting and editing of this manuscript. After using this tool, the authors reviewed and edited the
content as needed and take full responsibility for the content of the
published article.

\section*{Funding}
D.N. and C.V. are supported by the U.S. Department of
Energy under Contract No. DE-AC02-76SF00515. 

\section*{Acknowledgments}
The authors acknowledge the resources of the SLAC Shared Science Data
Facility (S3DF) at SLAC National Accelerator Laboratory. SLAC is operated
by Stanford University for the U.S. Department of Energy's Office of
Science. This work also benefited from computing resources provided by CERN (LXPLUS and HTCondor batch services).

%% file: paper/A_program_usage.tex
\section{Program usage and test run}
\label{sec:usage}

This appendix gives the build, the command that runs a BX, and the
bundled test run. The README of the repository describes the remaining options.

\paragraph{Build requirements}
The source builds with the \GP autotools
scripts,
\begin{quote}\small\ttfamily
./configure --enable-cuda --with-cuda-home=\$CUDA \textbackslash\\
\hspace*{2em}--with-cuda-arch=8.0 CXXFLAGS=-std=c++17\\
make -C src guinea-gpu
\end{quote}
into the executable \texttt{guinea-gpu} for one NVIDIA architecture,
\texttt{8.0} for the A100 or \texttt{7.5} for the RTX 2080 Ti. The
tested toolchain is GCC 11.5 with CUDA 12.8 on Red Hat Enterprise
Linux 9 (glibc 2.34), and only compute capabilities 7.5 and 8.0 have
been validated.

\paragraph{Running a BX}
\GPX reads \GP input files, takes the same command line, and
writes the same output files. The results of this article use the
runtime preset \texttt{gpx/preset.env} of the repository, which holds 42
environment settings, with the minimal command
\begin{quote}\small\ttfamily
set -a; source gpx/preset.env; set +a\\
guinea-gpu --acc\_file=acc.dat <ACCELERATOR> <PARAMETERS> result.out
\end{quote}
and one process per pinned CPU core. Without the preset,
\GPX runs double-precision FFTs and the host electron--positron loop, which
is valid but slower. Every run prints to standard error one
\texttt{[gpx]} receipt line per device path, with the route taken
(device, host, or the reason for a fallback), the run seed, most
random-stream keys, and the drain-free step time.

\paragraph{Test run}
The directory \texttt{gpx/} contains a validation script and an example BX, the
\FCCee~Z configuration of this paper with seed 12345, which runs with
\begin{quote}\small\ttfamily
gpx/run\_example.sh src/guinea-gpu out fcc\_z\\
python3 gpx/validate\_example.py out fcc\_z \textbackslash\\
\hspace*{2em}gpx/example/reference\_a100\_fcc\_z\_result.out
\end{quote}
and the script prints \texttt{PASS} when the receipts show the device
routes of the preset and every printed scalar lies within five standard
deviations of a reference ensemble of fifty \GP seeds
(\cref{tab:usage-expected}). Reference outputs from both GPU classes are
included. Rebuilt from the repository, the example passed on an A100 and on
an RTX 2080 Ti, where it took 37 and 48~s of wall time.

\begin{table}[tbp]
\caption{Accepted ranges (mean $\pm5\sigma$ of the fifty \GP seeds)
and the reference-run values for the \FCCee~Z example, seed 12345.}
\label{tab:usage-expected}
\centering\small
\begin{tabular}{lcc}
\toprule
Scalar & Accepted range & A100 reference \\
\midrule
\texttt{lumi\_ee} [m$^{-2}$] & $3.562$--$3.659\times10^{32}$ & $3.603\times10^{32}$ \\
\texttt{lumi\_fine} [m$^{-2}$] & $3.496$--$3.590\times10^{32}$ & $3.535\times10^{32}$ \\
\texttt{e\_pairs} & 137--735 & 439 \\
\texttt{n.1+n.2} & 1103--1143 & 1118.5 \\
\texttt{n\_phot1} & $0.1213$--$0.1320$ & $0.1276$ \\
\bottomrule
\end{tabular}
\end{table}

%% file: paper/B_physical_rates.tex
\section{Physical rates}
\label{sec:physics-tables}

\Cref{tab:absolute-rates} gives the absolute
means behind the relative comparisons of
\cref{sec:rates}, with standard errors over fifty
BXs. The yield estimators are those of \cref{sec:rates}  and the
luminosity is the per-BX $e^+e^-$ luminosity printed by both
simulators.

\begin{table}[tbp]
\caption{Absolute ensemble means and standard errors per BX.
$N_{e^\pm}$ is the weighted pair-particle production estimator,
$N_\gamma$ the physical saved-photon yield.}
\label{tab:absolute-rates}
\centering\footnotesize
\setlength{\tabcolsep}{3pt}
\resizebox{\linewidth}{!}{\input{tables/rates_absolute}}
\end{table}

%% file: tables/rates_absolute.tex
\begin{tabular}{llrrr}
\toprule
Configuration & Code & $\mathcal{L}_{ee}$ & $N_{e^\pm}$ & $N_\gamma$ \\
 & & [m$^{-2}$/BX] & [/BX] & [/BX] \\
\midrule
\multirow{2}{*}{\FCCee{} Z} & \GP & $3.6107\pm0.0014\times10^{32}$ & $1.12267\pm0.00063\times10^{3}$ & $4.8807\pm0.0043\times10^{10}$ \\
 & \GPX & $3.6107\pm0.0014\times10^{32}$ & $1.12276\pm0.00069\times10^{3}$ & $4.8876\pm0.0043\times10^{10}$ \\
\addlinespace[3pt]
\multirow{2}{*}{\FCCee{} ZH} & \GP & $8.6725\pm0.0035\times10^{32}$ & $3.5634\pm0.0017\times10^{3}$ & $6.6473\pm0.0045\times10^{10}$ \\
 & \GPX & $8.6725\pm0.0035\times10^{32}$ & $3.5629\pm0.0017\times10^{3}$ & $6.6446\pm0.0050\times10^{10}$ \\
\addlinespace[3pt]
\multirow{2}{*}{\FCCee{} $t\bar t$} & \GP & $7.8066\pm0.0027\times10^{32}$ & $3.1939\pm0.0012\times10^{3}$ & $4.0225\pm0.0042\times10^{10}$ \\
 & \GPX & $7.8065\pm0.0027\times10^{32}$ & $3.1932\pm0.0012\times10^{3}$ & $4.0238\pm0.0035\times10^{10}$ \\
\addlinespace[3pt]
\multirow{2}{*}{CLIC 380} & \GP & $9.4980\pm0.0063\times10^{33}$ & $5.9980\pm0.0048\times10^{4}$ & $1.56950\pm0.00078\times10^{10}$ \\
 & \GPX & $9.4978\pm0.0063\times10^{33}$ & $5.9948\pm0.0043\times10^{4}$ & $1.56867\pm0.00070\times10^{10}$ \\
\addlinespace[3pt]
\multirow{2}{*}{LCF 250} & \GP & $1.7646\pm0.0073\times10^{34}$ & $1.2574\pm0.0054\times10^{5}$ & $8.1499\pm0.0087\times10^{10}$ \\
 & \GPX & $1.7647\pm0.0073\times10^{34}$ & $1.2574\pm0.0054\times10^{5}$ & $8.1486\pm0.0086\times10^{10}$ \\
\addlinespace[3pt]
\multirow{2}{*}{\CCC{} 550 PS2} & \GP & $2.6448\pm0.0050\times10^{34}$ & $1.5506\pm0.0024\times10^{5}$ & $2.2220\pm0.0016\times10^{10}$ \\
 & \GPX & $2.6447\pm0.0050\times10^{34}$ & $1.5497\pm0.0024\times10^{5}$ & $2.2210\pm0.0018\times10^{10}$ \\
\bottomrule
\end{tabular}